\documentclass[letterpaper]{article}
\usepackage[T1]{fontenc}

\usepackage{geometry}
\usepackage{setspace}

\usepackage[articletitle=true]{achemso}

\usepackage{graphicx}
\usepackage{float}
\newfloat{scheme}{htbp}{los}
\floatname{scheme}{Scheme}
\floatname{chart}{Chart}
\newfloat{graph}{htbp}{loh}

\usepackage{chemformula} % Formulas using \ch{}
\usepackage[version = 4]{mhchem} % Formulas using \ce{}

\usepackage{color}
\usepackage{dsfont}
\usepackage[]{changes}
\usepackage{soul}
\usepackage{textgreek}

\usepackage{multirow}
\usepackage{xspace}
\usepackage{booktabs}
\usepackage{siunitx}
\usepackage{hyperref}
\newcommand{\SCw}[1]{{\color[RGB]{0,0,128}{[C. Su: {\it #1}\,]}}}
\newcommand{\SCx}[1]{{\color[rgb]{.6,.0,.3}{\sout{#1}}}}

\newcommand{\wjc}[1]{{\color[rgb]{.6,.1,.1}{[WJ: {\it #1}\,]}}}
\newcommand{\wjx}[1]{{\color[rgb]{.7,.7,.7}{\sout{#1}}}}

\newcommand{\rev}[1]{{\color[rgb]{0,0,1}{#1}}}
\newcommand{\del}[1]{{\color[rgb]{1,0,0}{\sout{#1}}}}
\newcommand{\revabbr}[1]{#1} %For Abbreviation of Chemical Formula, change color here
\newcommand{\revNotShow}[1]{#1} %For minor changes not highlighted

\newif\ifshowchanges
 \showchangesfalse % 不显示修订
\ifshowchanges
  \renewcommand{\del}[1]{}
\else
  \renewcommand{\rev}[1]{#1}
  \renewcommand{\del}[1]{}

  \renewcommand{\SCx}[1]{}
  \renewcommand{\SCw}[1]{}

  \renewcommand{\wjc}[1]{}
  \renewcommand{\wjx}[1]{}
\fi
\def\muB{$\mu\rm_{B}$\xspace}

\def\Ybion{Yb$^{3+}$\xspace}
\def\REion{RE$^{3+}$\xspace}

\def\Dyion{Dy$^{3+}$\xspace}
\def\Hoion{Ho$^{3+}$\xspace}
\def\Erion{Er$^{3+}$\xspace}

\def\BYB{Ba$_3$Yb(BO$_3$)$_3$\xspace}
\def\BTB{Ba$_3$Tm(BO$_3$)$_3$\xspace}
\def\BDB{Ba$_3$Dy(BO$_3$)$_3$\xspace}
\def\BHB{Ba$_3$Ho(BO$_3$)$_3$\xspace}
\def\BEB{Ba$_3$Er(BO$_3$)$_3$\xspace}

\def\BRB{Ba$_3$RE(BO$_3$)$_3$\xspace}
\def\BLB{Ba$_3$Lu(BO$_3$)$_3$\xspace}

\usepackage{authblk}

\author[1]{Cheng Su*}
\affil[1]{School of Physics, Beihang University, Beijing 100191, China}
\author[1,2]{Xinyang Liu*}
\affil[2]{Beijing National Laboratory for Condensed Matter Physics, Institute of Physics, Chinese Academy of Sciences, 100190 Beijing, China}
\author[1]{Tengfei Peng}
\author[1]{Zihang Gao}
\author[3]{Mingkai Gao}
\affil[3]{The High School Affiliated to Beijing Normal University, Beijing 100052, China}
\author[1]{Yonglin Wang}
\author[1]{Zhixing Hu}
\author[4,5]{\rev{Zhentao Huang}}
\affil[4]{\rev{Spallation Neutron Source Science Center, Dongguan 523803, China}}
\affil[5]{\rev{Institute of High Energy Physics, Chinese Academy of Sciences, Beijing 100049, China}}
\author[6]{\rev{Manh Duc Le}}
\affil[6]{\rev{ISIS Neutron and Muon Source, Science and Technology Facilities Council, Rutherford Appleton Laboratory, Didcot OX11 0QX, United Kingdom}}
\author[4,5]{Juping Xu}
\author[4,5]{Wen Yin}
\author[4,5]{\rev{Wei Luo}}
\author[4,5]{\rev{Xin Tong}}
\author[7,8]{Wei Li}
\affil[7]{CAS Key Laboratory of Theoretical Physics, Institute of Theoretical Physics, Chinese Academy of Sciences, Beijing 100190, China}
\affil[8]{Peng Huanwu Collaborative Center for Research and Education, Beihang University, Beijing 100191, China}
\author[7]{Gang Su}
\author[2]{Junsen Xiang$^\dag$}
\author[2]{Peijie Sun$^\ddag$}
\author[1]{Wentao Jin$^\S$}
\title{\rev{Crystal-Field–Dependent Magnetocaloric Effects in Triangular-Lattice Rare-Earth Borates: Insights into Sub-Kelvin Adiabatic Demagnetization Refrigeration}}

\date{
*These authors contributed equally to this work.\\
\dag Email: xiangjs@iphy.ac.cn\\
\ddag Email: pjsun@iphy.ac.cn\\
\S Email: wtjin@buaa.edu.cn
}

\begin{document}

\maketitle

\begin{abstract}
  \del{Frustrated} \rev{Triangular-lattice} magnets provide a promising platform for sub-Kelvin adiabatic demagnetization refrigeration (ADR), yet \del{a clear chemical design strategy remains lacking}\rev{the relationship between crystal electric field (CEF) states and magnetocaloric performance remains insufficiently understood}.
  Here we present a systematic investigation of the triangular-lattice borate family \BRB (RE = Dy, Ho, Er, Tm, Yb), revealing \del{a unified origin of their magnetocaloric behavior governed by}\rev{how} CEF states \rev{shape their distinct magnetocaloric responses}.
  Across the series, Kramers-ion compounds consistently exhibit enhanced magnetocaloric responses compared to non-Kramers counterparts, as their symmetry-protected ground-state doublets preserve low-energy magnetic entropy, whereas \del{CEF splitting in}\rev{the CEF level schemes of} non-Kramers compounds \del{quenches it, resulting in suppressed magnetocaloric responses}\rev{reduce the magnetic entropy available for field-induced modulation}.
  This systematic contrast gives rise to distinct cooling functionalities within a single material family under adiabatic demagnetization, as exemplified by Kramers-ion compounds: 
  \BYB achieves an ultra-low temperature of 25.6~mK \del{driven by extremely weak interactions and strong frustration}\rev{during quasi-adiabatic demagnetization}, demonstrating excellent performance for deep sub-Kelvin refrigeration; 
  \BDB exhibits efficient cooling under low magnetic fields, highlighting its potential for compact ADR applications; 
  \BEB represents a more complex Kramers-ion case, \rev{reaching 103~mK while exhibiting larger isothermal magnetic entropy changes at higher temperatures due to the low-lying CEF excitations.}\del{where low-lying CEF excitations modify the entropy distribution and complicate the low-temperature magnetic interactions, leading to a less concentrated magnetocaloric response.}
  More broadly, our results establish field-tunable CEF states, particularly Kramers doublets,
  as \del{a general design principle for high-performance ADR materials}\rev{key factors underlying the enhanced magnetocaloric performance observed in the Kramers members of this family}, providing \del{a viable route toward}\rev{valuable insights into} the development of next-generation \rev{rare-earth-based} solid-state refrigeration in the sub-Kelvin regime. 
\end{abstract}

%\section*{Keywords}

%Some journals require keywords: these normally should be given immediately after the abstract.

%\section*{Abbreviations}

%Some journals require a list of abbreviations: these normally should be given immediately after the keyswords (if required).

\section{1. Introduction}

The magnetocaloric effect (MCE), describing the temperature response of a magnetic material to an applied magnetic field, provides the physical basis for magnetic refrigeration from ambient conditions down to the sub-Kelvin regime \cite{Yu2003,Shirron2004,Gschneidner2005}, which is essential for quantum technologies and fundamental physics.
Since the pioneering realization of temperatures below 1~K by adiabatic demagnetization of hydrated paramagnets \cite{Giauque1933}, adiabatic demagnetization refrigeration (ADR) has become a key technique for accessing ultra-low temperatures.
Compared to dilution refrigeration, ADR offers advantages including the use of solid-state refrigerants and independence from scarce $^3$He resources \cite{Cho2009}, motivating continued efforts toward the development of advanced magnetic refrigerants for sub-Kelvin applications.
%In practice, the lowest attainable temperature is limited by magnetic ordering in the refrigerant, where a large fraction of the magnetic entropy is released \cite{Tokiwa2021,Watanabe2025}.
A central challenge in advancing ADR materials lies in maximizing and stabilizing the magnetic entropy at low temperatures while suppressing magnetic ordering, which otherwise limits the achievable base temperature \cite{Tokiwa2021,Watanabe2025}. 
Traditional hydrated paramagnetic salts such as 
Gd$_2$(SO$_4$)$_3$$\cdot$8H$_2$O, KCr(SO$_4$)$_2$$\cdot$12H$_2$O (CPA), and NH$_4$Fe(SO$_4$)$_2\cdot$12H$_2$O (FAA) achieve this by separating magnetic ions with water molecules, thereby weakening magnetic interactions and lowering the ordering temperatures \cite{Giauque1933,Daniels1954,Vilches1966}. 
However, their large interionic distances limit the volumetric entropy density, and the presence of water molecules leads to chemical instability and restricts operations in vacuum environments.
%Refrigerators need heated before working, which wil cause decomposition of coolants.

Frustrated magnets offer an alternative approach, where competing interactions or geometric frustration suppress long-range order while preserving substantial magnetic entropy at low temperatures \cite{Zhitomirsky2003,Sosin2005,Wolf2016,Tokiwa2021,Liu2022,Jesche2023,Li2024,Treu2025,GBWOTian,GBWOZhao}.
In addition, the absence of water molecules generally leads to improved chemical and thermal stability, which is advantageous for practical cryogenic applications.
Among these systems, triangular-lattice antiferromagnets (TLAFs) are particularly appealing, due to their inherent frustration and diverse field-induced quantum phase transitions \cite{Yamamoto2014,Sellmann2015}, which may further enhance the magnetocaloric response through quantum fluctuations \cite{Zhu2003,Wolf2011,Liu2021,Liu2022,Xiang2023KBGB,Jesche2023,Xiang2024,ZhangCD2024,Shu2026}.
%as indicated by studies on the spin supersolid candidate Na$_2$BaCo(PO$_4$)$_2$ and related materials \cite{Xiang2024,ZhangCD2024}. 
%\wjx{The existence of QPT can further enhance MCE and lead to a divergent Gr\"uneisen ratio at non-zero field \cite{Zhu2003,Wolf2011,Liu2021,Li2024} 
These features make TLAFs a promising platform for exploring high-performance ADR refrigerants, especially in multi-stage or cascade cooling schemes \cite{Liu2022,Xiang2023KBGB}.

Despite extensive studies, clear material design principles for optimizing magnetocaloric performance in the sub-Kelvin regime remain elusive.
%	\cite{Jaime2002,Zapf2006,Tokiwa2009,Song2023}.
In rare-earth-based TLAFs, the crystal electric field (CEF) plays a decisive role in determining the low-energy magnetic degrees of freedom, thereby \del{governing}\revNotShow{influencing} both the magnitude of magnetic entropy and its tunability under applied magnetic fields.
In particular, the difference between Kramers and non-Kramers ions leads to fundamentally different ground states, providing a potential route to tune the available low-energy magnetic entropy.
However, how CEF states \del{determine}\revNotShow{shape} the field-tunable entropy landscape, and accordingly the magnetocaloric performance, remains poorly understood, hindering the \del{development of design principles for high-performance ADR materials}\rev{identification of the microscopic factors that enable efficient sub-Kelvin cooling}.
The triangular-lattice rare-earth borate family \BRB provides an ideal platform for such a study, as it hosts a wide range of rare-earth ions within a structurally clean framework and exhibits diverse magnetic behaviors \cite{Gao2018,Kelly2020,Zeng2020,Bag2021,Cho2021,Jiang2022,Ennis2024,Kelly2025,Klinger2026}.
While promising magnetocaloric performance has been reported in selected members \cite{Klinger2026, Kelly2020}, a systematic investigation across the rare-earth series is still lacking.

In this work, we present a systematic and comparative study of the structural, magnetic, and magnetocaloric properties of \BRB (RE = Dy, Ho, Er, Tm, Yb).
No magnetic ordering is detected above \del{0.4~K in all magnetic members, while \BTB remains nonmagnetic down to 1.8~K}\rev{0.1~K in these compounds}. 
Kramers-ion members exhibit pronounced and complementary magnetocaloric functionalities: \BYB \revabbr{ (BYB)} reaches an ultra-low temperature of 25.6~mK, while \BDB\revabbr{ (BDB)} achieves efficient cooling under low magnetic fields.
\BEB\revabbr{ (BEB)} represents a more complex Kramers-ion case with low-lying CEF excitations, which \del{modulate the magnetocaloric response and lead to a moderate temperature change}\rev{contribute to larger isothermal magnetic entropy changes at higher temperatures}.
In contrast, non-Kramers members exhibit strongly suppressed magnetocaloric responses, consistent with their \del{nonmagnetic singlet ground states}\rev{reduced low-temperature magnetic entropy associated with their CEF level structures}.
A systematic comparison across the rare-earth series reveals that magnetocaloric performance is \del{governed}\rev{strongly influenced} by the underlying CEF schemes.
These results establish a unified CEF-based understanding of MCEs in \del{frustrated}\rev{triangular-lattice} rare-earth borates and provide a \del{framework for designing high-performance}\rev{basis for understanding and optimizing} rare-earth-based ADR materials in the sub-Kelvin regime.

\section{2. Experimental Section}

%The usual experimental details should appear here. This could include a table,
%which can be referenced as Table~\ref{tbl:example}. Notice that the caption is
%positioned at the top of the table.

\subsection{2.1. Sample Synthesis.}
Polycrystalline samples of \BRB were synthesized by conventional solid-state reaction method.
Stoichiometric amounts of H$_3$BO$_3$, BaCO$_3$ and RE$_2$O$_3$ were thoroughly ground in an agate mortar, with an additional 5--6~\% H$_3$BO$_3$ and BaCO$_3$ added to compensate for possible volatilization during the heat treatment.  The mixtures were pressed into pellets and sintered in alumina crucibles at 900--1000~$^\circ$C. After each sintering, the pellet was subjected to intermediate grinding, re-pressing, and re-sintering several times to improve the purity.

\subsection{2.2. Crystal Structure Characterizations.}
Phase purity was confirmed by X-ray diffraction (XRD) using a Bruker D8 Advance diffractometer with Cu-K$\alpha$ radiation ($\lambda$ = 1.5406~\AA). Neutron powder diffraction (NPD) experiments on \del{\BYB}\revabbr{BYB} and \del{\BEB}\revabbr{BEB} were conducted on the total-scattering time-of-flight (TOF) diffractometer MPI (Multi-Physics Instrument) at China Spallation Neutron Source (CSNS, Dongguan, China) \cite{MPIRef}.
To reduce neutron absorption, samples were synthesized using $^{11}$B-enriched H$_3$BO$_3$.
Approximately 1.5~g of each polycrystalline sample was loaded into a vanadium-nickel alloy can and measured at room temperature. Diffraction data were collected using three detector banks located at scattering angles of 2$\theta = $ 156$^\circ$, 132$^\circ$, and 62$^\circ$, providing a wide \textit{Q} range.
Rietveld refinements to the diffraction patterns were carried out using the FULLPROF program suite \cite{FULLPROF}.

\subsection{2.3. Magnetic Property \rev{and Heat Capacity} Measurements.}
DC magnetization was measured using a Quantum Design Magnetic Property Measurement System (MPMS) equipped with a $^3$He insert.
Temperature-dependent magnetization $M(T)$ was measured under an applied field of 0.1~T in the temperature range of 0.4--300~K.
Isothermal magnetization $M(H)$ was measured at 0.4 and 1~K under magnetic fields up to 7~T, except for \BTB \revabbr{ (BTB)}, for which only data at 1.8~K were collected due to its nonmagnetic behavior at low temperatures. 
\rev{
Heat capacity was measured using a Quantum Design Physical Property Measurement System (PPMS) equipped with a dilution refrigerator insert, over the temperature range of 0.1--30~K under selected magnetic fields up to 9~T.
}

\subsection{2.4. Quasi-Adiabatic Demagnetization Refrigeration Measurements.}
Quasi-ADR measurements were performed using a homemade setup integrated into a Quantum Design Physical Property Measurement System (PPMS) \cite{Xiang2023KBGB}.
For MCE measurements, polycrystalline \BRB samples of 3~g were mixed with silver powders in a 1:1 mass ratio to enhance thermal conductivity. 
The sample temperature during demagnetization was monitored utilizing a field-calibrated RuO$_2$ thermometer attached to the surface of the pelletized sample \rev{and thermally coupled using GE varnish. 
The RuO$_2$ thermometer was calibrated down to 14~mK, with its magnetoresistance characterized by field sweeps over 0--9~T at temperatures down to 50~mK.
During demagnetization, the magnetic field was swept down at a rate of 50~Oe/s. 
After the field reached zero, the sample was allowed to relax for 1~h to promote thermal equilibration between the sample and the thermometer.}
An additional guard stage composed of single crystals Gd$_3$Ga$_5$O$_{12}$ (GGG, $\sim$20~g), a widely used commercial magnetic refrigerant, was employed to shield the inner sample from thermal perturbations and parasitic heat leaks from the PPMS chamber.
The guard stage was thermally isolated from the sample via an adiabatic support, ensuring that it did not contribute to the sample's intrinsic cooling performance.

\rev{
\subsection{2.5. Inelastic Neutron Scattering.}
Inelastic neutron scattering (INS) experiments were conducted on $^{11}$B-enriched polycrystalline BYB and BTB.
For BYB, approximately 8.7~g of polycrystalline sample was measured using the direct-geometry time-of-flight spectrometer MARI (ISIS, UK).
For BTB, approximately 7.1~g of polycrystalline sample was measured using the high-energy direct-geometry spectrometer HD (CSNS, China) \cite{HDRef}.
Both samples were measured at 5~K and 200~K
\rev{using the multi-E$_i$ mode. The incident neutron energies were
$E_i$ = 150, 80, 27.5, 11.2, and 9.2~meV for BYB, and 108, 50, 29, and 6~meV for BTB.}
}

\section{3. Results and Discussion}

\subsection{3.1. Structural Properties}

\begin{figure*}[htbp]
	\centering
	\includegraphics[width=0.8\textwidth]{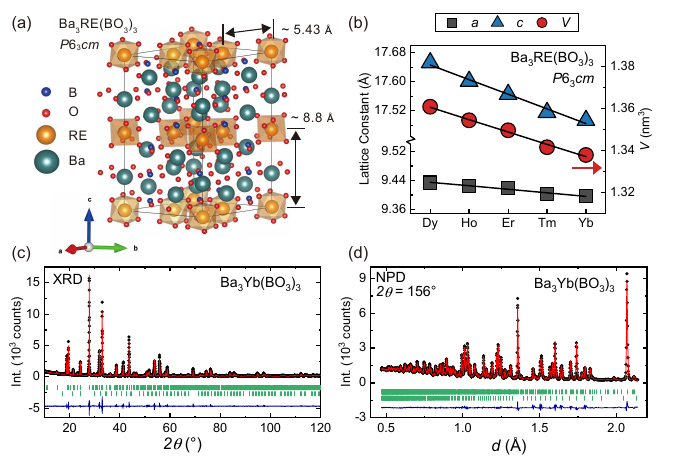}
	\caption{\label{fig:StructureDiffraction}  
		(a) Crystal structures of \BRB (RE = Dy, Ho, Er, Tm, Yb) with a hexagonal structure.
        (b) Refined room-temperature lattice constants ($a$ and $c$) and unit cell volume ($V$) of \BRB, showing a systematic decrease with increasing atomic number of the rare-earth ions.
        The solid lines are guides to the eye.
		Refinement results of room-temperature XRD pattern of polycrystalline \del{\BYB}\revabbr{BYB} (c), and those of room-temperature NPD data for $^{11}$B-substituted \del{\BYB}\revabbr{BYB} collected using detector banks at 2$\theta = 156^\circ$ (d). Solid circles represent the observed intensities, and red solid lines are the calculated profiles. The blue lines stand for the difference observed and calculated intensities. The green ticks mark the positions of Bragg reflections.
	}
\end{figure*}

	The \BRB family crystallizes in two distinct structural variants, namely a trigonal phase (space group $R\bar{3}$) and a hexagonal phase (space group $P6_3$\textit{cm}), depending on synthesis conditions and the choice of rare-earth ion \cite{Cox1994,Khamaganova1999,Rayko2017,Kelly2020}.
	All five members investigated here crystallize in the hexagonal structure (Fig.~\ref{fig:StructureDiffraction}(a)), as consistently confirmed by XRD and NPD measurements (see Fig.~\ref{fig:StructureDiffraction}(c-d), as well as Fig. S1 and Fig. S2 in the Supporting Information \revNotShow{(SI)}\cite{SI}).
    These structural motifs establish the geometric framework for magnetic interactions and determine the local environments governing the CEF experienced by the rare-earth ions.
	
    Rietveld refinements were performed on room-temperature XRD data for all \BRB compounds, with NPD data additionally included for $^{11}$B-substituted \del{\BEB}\revabbr{BEB} and \del{\BYB}\revabbr{BYB} to improve sensitivity to light elements oxygen and boron.
    In all cases, the refined structures closely match the initial models with minimal impurities \cite{Li2004,Bag2021}.
    Notably, the refined boron and oxygen positions in hexagonal \BRB (see Table S1, and Table S2 in the \del{Supporting Information}\revNotShow{SI \cite{SI}}) \del{provides}\revNotShow{provide} additional insight into the local coordination environments of the two nonequivalent \REion sites, which are expected to generate distinct CEF environments and influence the magnetic properties \cite{Ennis2024}.

	Within the hexagonal phase, the lattice constants and unit-cell volume decrease monotonically with increasing atomic number of the rare-earth element, consistent with the lanthanide contraction (Fig.~\ref{fig:StructureDiffraction}(b)).
    The rare-earth ions form a slightly distorted triangular lattice, with two thirds occupying the Wyckoff 4b sites (2/3, 1/3, $z_1$) and the remaining one third located at the 2a sites (0, 0, $z_2$).
	The small but non-zero value of $z_1 - z_2$ reflects a slight deviation from a perfect planar triangular lattice.
	Our refinements indicate that this deviation is negligible, justifying an effective two-dimensional (2D) description that favors magnetic frustration,
    where the in-plane nearest-neighbor RE-RE distance ($\sim$5.4~\AA) is much smaller than the interlayer spacing ($\sim$8.8~\AA) (Fig.~\ref{fig:StructureDiffraction}(a)),
    consistent with previous studies on \BRB \cite{Gao2018,Cho2021,Ennis2024}.

    \subsection{3.2. Magnetic properties and Magnetocaloric effect}
    
\begin{figure}
		\centering
		\includegraphics[width=0.95\linewidth]{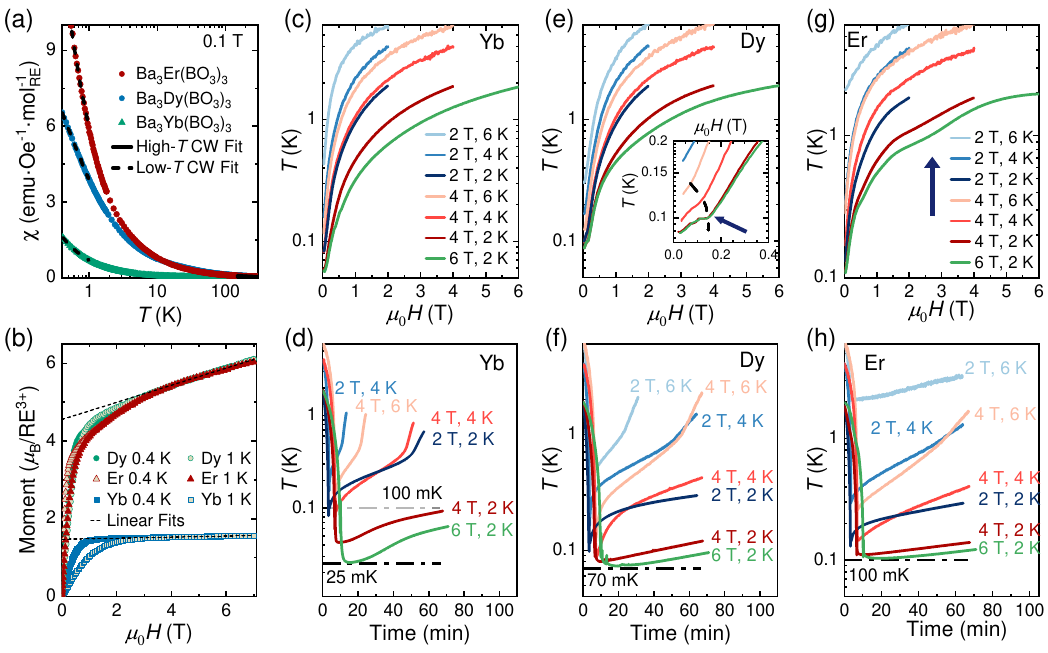}
		\caption{\label{fig:YbDyEr}  
			(a) DC magnetic susceptibility and (b) isothermal magnetization of \del{\BEB}\revabbr{BEB}, \del{\BYB}\revabbr{BYB}, and \del{\BDB}\revabbr{BDB}.
            The solid and dashed lines in (a) show the CW fits over 150--300~K (high-$T$) and 0.4--1~K (low-$T$), respectively. The dashed lines in (b) represent  linear fits to the high-field magnetization.
            Temperature evolution during the demagnetization process, starting from different initial conditions, is shown as a function of magnetic field and time for \del{\BYB}\revabbr{BYB} (c,d), \del{\BDB}\revabbr{BDB} (e,f), and \del{\BEB}\revabbr{BEB} (g,h).
            An enlarged view of the low-field region for \del{\BDB}\revabbr{BDB}\ is shown in the inset of (e), highlighting a subtle anomaly near $\sim$140~mT.
            The arrow in (g) marks a field-induced anomaly near $\sim$3~T for \del{\BEB}\revabbr{BEB}.}
	\end{figure}

\begin{figure}[htbp]
		\centering
		\includegraphics[width=0.75\linewidth]{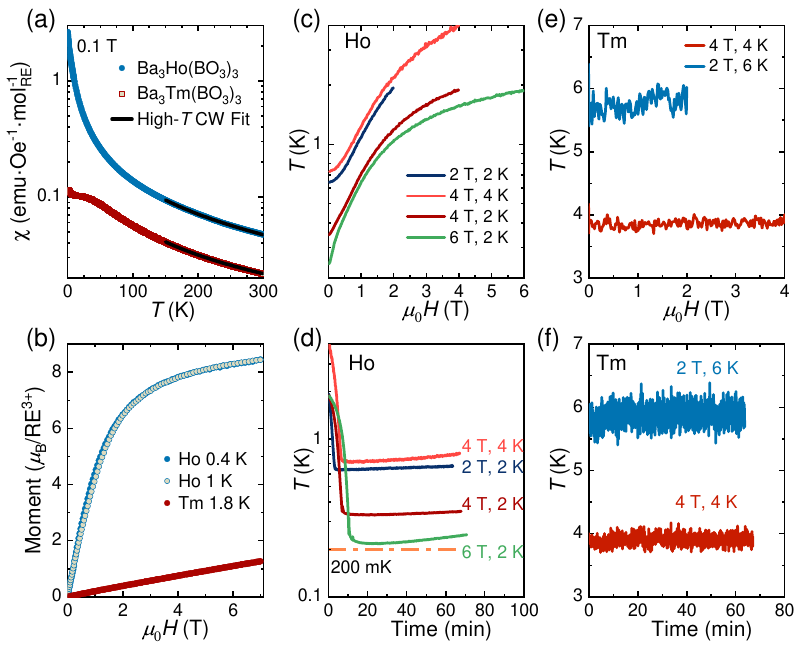}
		\caption{\label{fig:HoTm}  
			(a) DC magnetic susceptibility and (b) isothermal magnetization of \del{\BHB}\revabbr{BHB} and \del{\BTB}\revabbr{BTB}.
            The solid lines in (a) show the CW fits over 150--300~K. 
            Temperature evolution during the demagnetization process, starting from different initial conditions, is shown as a function of magnetic field and time for \del{\BHB}\revabbr{BHB} (c,d) and \del{\BTB}\revabbr{BTB} (e,f).
		}
	\end{figure}

    To elucidate the magnetocaloric behavior across the rare-earth series, we examine their magnetic properties and entropy evolution in a comparative manner.
    No signatures of magnetic ordering are observed above 0.4~K in all investigated compounds, \del{enabling efficient}\rev{which is favorable for} sub-Kelvin magnetocaloric cooling.
    As summarized in Table~\ref{Table:CWFit}, Curie–Weiss (CW) fits to the high-temperature magnetic susceptibility (150--300~K, Fig.~\ref{fig:YbDyEr}(a) and Fig.~\ref{fig:HoTm}(a)) yield effective magnetic moments ($\mu\rm_{eff}$) in good agreement with the expected free-ion values for all compounds, confirming their well-defined local moments. With this experimental basis established, clear systematic trends emerge across the series, including a pronounced distinction in the magnetocaloric behavior between Kramers and non-Kramers ions, \del{governed by the role of CEF effects in controlling}\rev{highlighting the decisive role of CEF states in shaping} low-energy magnetic entropy. 

    \begin{table}[htbp]
		\caption{\label{Table:CWFit} 
				 Weiss temperature $\theta$ and effective magnetic moment $\mu\rm_{eff}$ of \BRB obtained from CW fits over different temperature ranges. $\mu\rm_{eff,th}$ denotes the theoretically expected free-ion value. \rev{Estimated frustration factors $f = |\theta| / T\rm_N$ calculated using $\theta$ from the low-$T$ CW fits (0.4--1~K), are also listed.}
		}
		\centering
				\begin{tabular}{
                l
                c
                S[table-format=2.2]
                S[table-format=2.2]
                S[table-format=2.2]
                S[table-format=3.0]
                S[table-format=1.2]
                c
                c}
                \toprule
                   \multirow{2}{*}{Compound} & \multirow{2}{*}{\rev{Abbreviation}} & \multicolumn{3}{c}{High-$T$ Fit \rev{(150--300~K)}} & \multicolumn{2}{c}{Low-$T$ Fit \rev{(0.4--1~K)}} & \multirow{2}{*}{\rev{$T\rm_N$ (mK)}} &\multirow{2}{*}{\rev{$f=|\theta|/T\rm_N$}} \\
                    \cmidrule(lr){3-5} \cmidrule(lr){6-7}
				\multicolumn{1}{c}{}
        & \multicolumn{1}{c}{}	  & {$\theta$ (K)}      &  {$\mu\rm_{eff}$ (\muB)}  &  {$\mu\rm_{eff,th}$ (\muB)}   & {$\theta$ (mK)} &  {$\mu\rm_{eff}$ (\muB)}  & &  \\
                \midrule
					\BDB & BDB		  & -7.74 &	10.53 &10.63    		 & -471      &	6.76 & \rev{<100} & \rev{> 4.7}\\
					\BHB & BHB		  & -11.79  &	11.23 &10.60   		 & —      &	— & — &	—\\
					\BEB & BEB		  & -5.66 &	9.59  &9.59    		 & -139      &	7.37 & \rev{$\approx$100}\cite{Ennis2024} & \rev{$\approx$1.4}\\
					\BTB & BTB		  & -16.76 &	7.35  &7.57   	 & —      &	— &— &	—\\
					\BYB & BYB		  & -108.25 &	4.81   &4.54    		 & -49      &	2.42 & \rev{<20}\cite{BYB_10mK} & \rev{> 2.4}\\
                \bottomrule
				\end{tabular}
	\end{table}

    We begin with \del{\BYB}\revabbr{BYB}, a typical Kramers-ion system, which exhibits a pronounced magnetocaloric response \del{governed by low-energy}\rev{associated with its ground-state} Kramers doublets.
	The low-temperature CW fit (0.4--1~K, Fig.~\ref{fig:YbDyEr}(a)) yields a reduced effective moment of $\mu\rm_{eff}$ = 2.42~\muB and a Weiss temperature of $\theta$ = $-$49~mK, \del{reflecting the formation of an} \rev{indicating extremely weak AFM interactions.} The effective spin-1/2 ground-state doublet, as commonly observed in Yb-based magnetic systems \cite{Hashimoto2003,Guo2019NBYB,Khatua2022}, \del{together with extremely weak AFM interactions} \rev{is independently supported by our INS and heat-capacity measurements, as discussed in Section 3.3}.
	The $M(H)$ curves (Fig.~\ref{fig:YbDyEr}(b)) approach saturation at high fields with an additional linear contribution from Van Vleck paramagnetism.
	After subtracting this linear term, the saturated moment of \Ybion is estimated to be 1.47~\muB, consistent with the expected value of 1.4~\muB for an effective spin-1/2 state with a Landé $g$ factor of $g$ = 2.79 extracted from $\mu\rm_{eff}$  = \del{$g\sqrt{S(S+1)}$}\rev{$g\sqrt{J(J+1)} \mu\rm_B$ with effective $J$ = 1/2}.
    \rev{Our unpublished measurements reveal no magnetic ordering down to 20~mK \cite{BYB_10mK}, yielding an estimated frustration factor of $f=|\theta|/T_{\mathrm{N}}>2.4$ (Table~1).}
	\del{Such}\rev{The} weak interactions \del{, combined with geometric frustration, strongly suppress magnetic ordering and preserve}\rev{favor the preservation of} magnetic entropy down to very low temperatures, leading to a pronounced MCE.
    As shown in Fig.~\ref{fig:YbDyEr}(c,d),
    \del{\BYB}\revabbr{BYB} reaches a minimum temperature of 25.6~mK upon demagnetization from 2~K and 6~T, and maintains the temperature below 100~mK for more than 50~min, establishing it as an excellent candidate for ultra-low-temperature ADR.

    In contrast to \del{\BYB}\revabbr{BYB}, where weakly interacting Kramers doublets enable ultra-low-temperature cooling, \del{\BDB}\revabbr{BDB} exhibits a larger interaction scale and enhanced low-field magnetocaloric response.
	The low-temperature CW fit (0.4--1~K, Fig.~\ref{fig:YbDyEr}(a)) yields 
    an effective moment of $\mu\rm_{eff}$ = 6.76~\muB and a Weiss temperature of $\theta$ = $-$471~mK, \del{indicating}\rev{consistent with} the formation of a CEF-induced effective spin-1/2 ground state with moderate AFM interactions. 
	The $M(H)$ curves (Fig.~\ref{fig:YbDyEr}(b)) show a linear high-field contribution from Van Vleck paramagnetism, similar to \del{\BYB}\revabbr{BYB}.
	After the subtraction, the saturated moment is estimated to be 4.55 \muB per \Dyion ion.	
    Despite stronger magnetic interactions, \rev{no magnetic ordering is observed above 0.1~K, as evidenced by the heat-capacity measurements (Fig.~S4 in the SI\cite{SI}), yielding $f$ > 4.7.
    The absence of magnetic ordering, together with the estimated frustration factor, suggests a role of magnetic frustration in preserving low-temperature magnetic entropy in BDB.}
    \del{\BDB}\revabbr{BDB} exhibits efficient magnetocaloric cooling (Fig.~\ref{fig:YbDyEr}(e,f)), particularly under low magnetic fields.
    Starting from an initial field of 2~T, substantial cooling is already achieved, reaching a base temperature of 97.4~mK from 2~K.
    Increasing the field further improves the performance, with a minimum temperature of 73.0~mK obtained from 6~T and 2~K (Fig.~\ref{fig:YbDyEr}(f)).
    Notably, anomalies in the $T(B)$ curves near $\sim$140~mT (inset of Fig.~\ref{fig:YbDyEr}(e)) hint a \revNotShow{possible} field-induced quantum phase transition, where enhanced spin fluctuations \revNotShow{may} promote entropy accumulation and strengthen the MCE \cite{Zhitomirsky2003,Zhu2003,Garst2005,Xiang2024}.
    These features make \del{\BDB}\revabbr{BDB} particularly attractive for low-field ADR applications.

    Extending this trend within the Kramers-ion systems, \del{\BEB}\revabbr{BEB} represents a more complex case\del{, exhibiting moderate magnetocaloric performance due to} \rev{influenced by} low-lying CEF excitations.
	The low-temperature CW analysis (0.4--1~K, Fig.~\ref{fig:YbDyEr}(a)) yields $\mu\rm_{eff}$ = 7.37 \muB and $\theta$ = $-$139~mK, \del{indicating the formation of}\rev{consistent with} an effective spin-1/2 ground-state \del{manifold}\rev{doublet} with AFM interactions on the order of $\sim$100~mK.
	\del{This energy scale is consistent with the reported magnetic transition near 100~mK \cite{Ennis2024}.}
    \rev{Combining $|\theta|$ with the reported transition near 0.1 K yields $f \approx 1.4$ \cite{Ennis2024}.}
	The $M(H)$ curves (Fig.~\ref{fig:YbDyEr}(b)) remain unsaturated at high fields, reflecting contributions from low-lying CEF excitations.
	In ADR measurements, \del{\BEB}\revabbr{BEB} reaches a base temperature of 103.0~mK upon demagnetization from 6~T and 2~K (Fig.~\ref{fig:YbDyEr}(g,h)), confirming its capability as a sub-Kelvin refrigerant.
    However, the temperature evolution during demagnetization shows a more complex behavior, with a field-induced anomaly near 3~T as indicated by the arrow in Fig.~\ref{fig:YbDyEr}(g).
    This anomaly \del{can be attributed to}\rev{may be associated with} low-energy CEF doublets at 0.8~meV and 1.9~meV \cite{Ennis2024}, which \del{lead to}\rev{could give rise to} field-induced CEF level crossings and a complicated entropy-field relationship \rev{(Sec.~3 in the SI\cite{SI})}.
    These low-lying CEF excitations modify the entropy distribution and \del{complicate the low-temperature magnetic interactions}\rev{its field dependence}, contributing to the slightly higher base temperature of \del{\BEB}\revabbr{BEB} compared to \del{\BDB}\revabbr{BDB}, despite their similarities in other aspects. 
    \rev{However, the ultimate cooling limit cannot be determined by the single-ion CEF scheme alone, as the collective magnetic interactions also become relevant at the lowest temperatures.}

	In contrast to the Kramers-ion systems, the non-Kramers compounds \del{\BHB}\revabbr{BHB} and \del{\BTB}\revabbr{BTB} exhibit suppressed magnetocaloric responses, especially the latter.
    In these systems, CEF splitting \del{lifts the ground-state degeneracy and can}\rev{can produce a weakly field-tunable CEF level scheme with multiple low-lying excitations or even} stabilize a nonmagnetic singlet ground state with a large excitation gap, thereby quenching the low-energy magnetic entropy.
    \del{This gap hinders thermal fluctuations and field-induced magnetic moment rearrangement.}\rev{Such CEF level structures limit the redistribution of low-temperature magnetic entropy under an applied field}.
    As a result, the low-temperature magnetic response is only weakly tunable by external fields, leading to limited or absent MCE.
    For \del{\BHB}\revabbr{BHB}, although no magnetic ordering is observed above 0.4~K (Fig.~\ref{fig:HoTm}(a)) \rev{and even above 0.1~K (Fig.~S6 in the SI \cite{SI})}, the $M(H)$ curves (Fig.~\ref{fig:HoTm}(b)) show nonlinear field dependence with weak temperature variation, indicating a CEF-dominated response.
    Consequently, only limited cooling is achieved, with a minimum temperature of $\sim$ 217~mK  upon demagnetization from 6~T and 2~K  (Fig.~\ref{fig:HoTm}(c)).
    This behavior \del{can be attributed to}\rev{may be associated with} multiple low-lying CEF excitations of \Hoion, which distribute magnetic entropy over a broad temperature range \cite{Guo2019NBRB} and lead to enhanced thermal stability (Fig.~\ref{fig:HoTm}(d)).
	For \del{\BTB}\revabbr{BTB}, the magnetic response is dominated by Van Vleck paramagnetism, consistent with a nonmagnetic singlet ground state, similar to that observed in many Tm-based materials where the magnetic degrees of freedom are largely frozen at low temperatures\cite{Zinkin1996,Sanders2017,Cevallos2018,Guo2019NBRB,Guo2019RBRB}.
    The susceptibility develops a broad feature with temperature and the $M(H)$ curve remains linear without saturation (Fig.~\ref{fig:HoTm}(a,b)).
    Consequently, no detectable MCE is observed (Fig.~\ref{fig:HoTm}(e,f)), reflecting nearly complete suppression of magnetic entropy available for ADR.

    \subsection{\rev{3.3. Thermodynamic and Spectroscopic Characterizations}}

    \begin{figure}[htbp]
		\centering
		\includegraphics[width=0.6\linewidth]{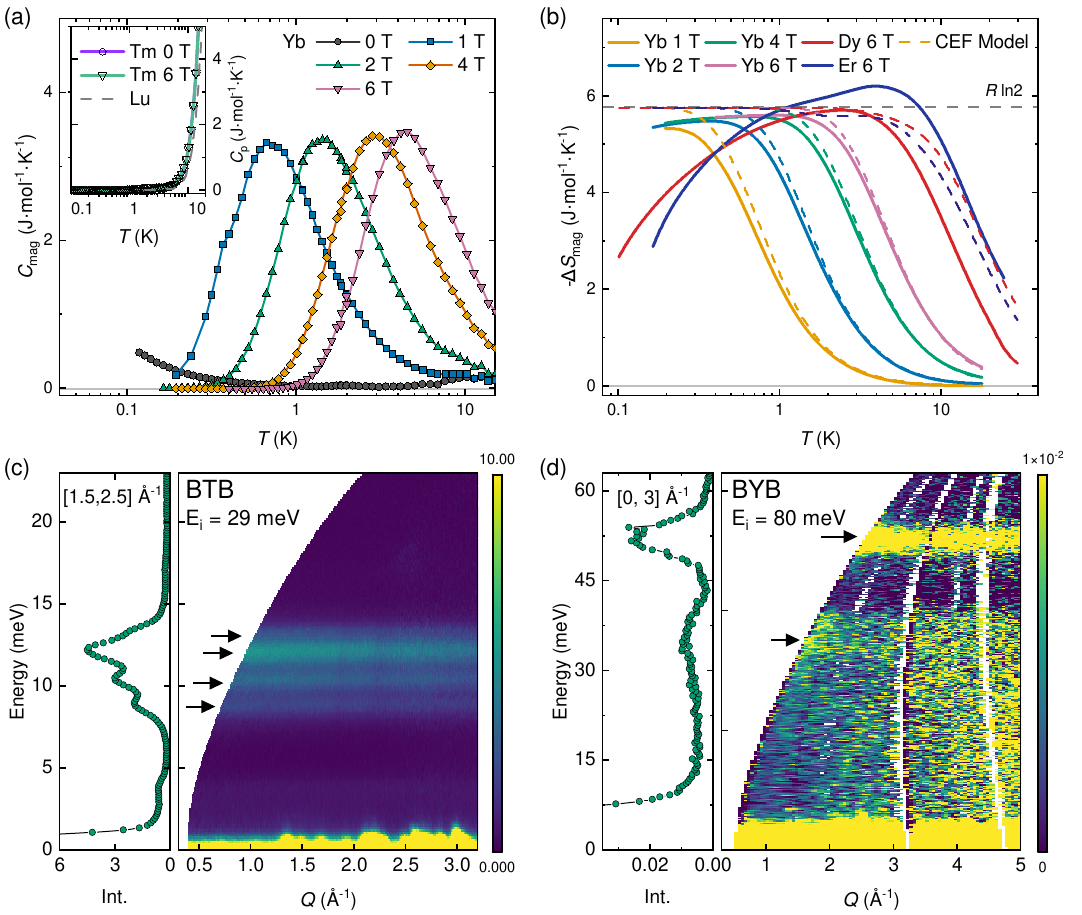}
		\caption{\label{fig:DRHC}  
			\rev{
            (a) Field-dependent magnetic heat capacity ($C\rm_{mag}$) of BYB.
            The inset shows the total heat capacity ($C\rm_{p}$) of BTB and the nonmagnetic reference compound \BLB.
            (b) Isothermal magnetic entropy changes ($-\Delta S\rm_{mag}$) of BYB, BEB, and BDB upon demagnetization from different initial fields to zero field (solid lines).
            The dashed lines are the corresponding magnetic entropy changes calculated using CEF models.
            (c,d) Dynamical structure factors $S(Q,E)$ of BTB (c) and BYB (d), measured at 5~K with incident neutron energies of $E_i=29$ and 80~meV, respectively. 
            The corresponding energy cuts integrated over the $Q$ ranges indicated in the figure are shown alongside each spectrum.
            } 
		}
	\end{figure}
    \rev{
    To further elucidate the thermodynamic origins of the observed magnetocaloric behavior, we investigated the field-dependent heat capacity of the series.
    For the three Kramers-ion compounds, the phonon contributions were subtracted to obtain the magnetic heat capacities ($C\rm_{mag}$, see Section 2 in the SI \cite{SI}). 
    For the non-Kramers compounds, the separation of phonon and magnetic contributions is less straightforward due to the influence of CEF excitations.
    For BYB, the zero-field $C\rm_{mag}$ increases gradually upon cooling towards 0.1~K (Fig.~\ref{fig:DRHC}(a)).
    Increasing magnetic field induces broad maxima that shift progressively to higher temperatures, consistent with Zeeman splitting of the ground-state doublet.
    In contrast, BTB exhibits very small low-temperature heat capacities at both 0 and 6~T, with negligible differences between them, closely following the heat capacity of the nonmagnetic analogue \BLB (inset of Fig.~\ref{fig:DRHC}(a)).
    These contrasting field responses are consistent with their corresponding temperature responses during demagnetization.}
    
    \rev{
    To further characterize the MCE, the entropy-temperature curves of the Kramers-ion compounds under different magnetic fields were reconstructed from heat-capacity measurements.
    Fig.~\ref{fig:DRHC}(b) shows the isothermal magnetic entropy changes 
    [$-\Delta S_{\mathrm{mag}}(T,H)
    = S_{\mathrm{mag}}(T,0)-S_{\mathrm{mag}}(T,H)$]
    for demagnetization to zero field.
    For BYB, larger field changes extend the temperature range of significant entropy changes, with a substantial entropy change observed below 2~K for demagnetization from 6~T.
    For the same field change of 6 T, $|\Delta S\rm_{mag}|$ of BDB reaches a comparable maximum but decreases more rapidly upon cooling.
    Although BDB does not show any sharp transition in zero-field heat capacity down to 0.1~K, its low-temperature $C\rm_{mag}$ is much larger than that of BYB (Fig. S3(b) and Fig. S4(b) in the SI\cite{SI}). 
    This suggests that spin correlations develop at higher temperatures in BDB, potentially reflecting stronger dipolar interactions than in BYB.
    By comparison, BEB exhibits a broad maximum in the estimated $|\Delta S_{\mathrm{mag}}|$, slightly above $R\ln2$ .
    Moreover, its entropy change extends to higher temperatures than those of BYB and BDB under the same conditions.
    This enhanced and broader response is attributed to additional field-dependent magnetic entropy associated with the low-lying CEF excitations beyond the contribution of the ground-state doublet \cite{Ennis2024} (Fig. S5 in the SI\cite{SI}).
    Together, these thermodynamic characterizations complement the quasi-ADR measurements and provide a basis for comparing the MCEs across the series.}
    % The calculated entropy changes shown by dashed lines in Fig.~\ref{fig:DRHC}(b) are discussed in Section~3.4.

    \rev{
    To establish the relevant CEF energy scales, we performed INS experiments on BTB and BYB, representing the non-Kramers- and Kramers-ion systems, respectively.
    The lowest observed CEF excitations are located at approximately 9~meV and 34~meV, respectively (Fig.~\ref{fig:DRHC}(c,d)).
    Measurements using lower incident neutron energies did not reveal additional low-energy CEF levels (Fig. S8(c) and Fig. S9(c) in the SI\cite{SI}).
    The 34~meV CEF level is also consistent with the recent Raman spectroscopy results \cite{Deswal2026}.
    Both excitation energies are far larger than the thermal energy scale of the sub-Kelvin regime.
    The large CEF excitation gap in BYB ($\sim$400~K), together with its effective spin-1/2 magnetic response, supports a well-isolated Kramers ground-state doublet. 
    In contrast, the sizable CEF excitation gap in BTB ($\sim$104~K), combined with its Van Vleck paramagnetism and negligible low-temperature magnetic heat capacity, is consistent with a nonmagnetic singlet ground state.
    These findings provide an experimental basis for examining how the contrasting CEF states and their field responses govern the MCE in the following section.}

    \subsection{3.4. Correlation Between CEF Scheme and Magnetocaloric Performance}

	\begin{table}[htbp]
		\caption{Lowest attainable temperatures $T\rm_{min}$ (mK) of \BRB under different initial conditions. 
        \rev{The standard deviations of the temperature readings near the respective minima are below 0.04~mK for BEB, BDB, and BYB measurements starting from 2~K \cite{SI}.}
		}
		\label{Table:LowestT}
		\centering
		\begin{tabular}{
        l
        S[table-format=4.1]
        S[table-format=4.1]
        S[table-format=4.1]
        S[table-format=4.1]
        S[table-format=4.1]
        S[table-format=4.1]
        S[table-format=4.1]}
        \toprule
                %& \multicolumn{7}{c}{$T\rm_{min}$ (mK) under different initial conditions} \\
                %\cmidrule(lr){2-8}
			Compound & {6~T, 2~K} & {4~T, 2~K}  & {2~T, 2~K} & {4~T, 4~K} & {4~T, 6~K} & {2~T, 4~K} & {2~T, 6~K}\\
		\midrule
			\del{\BTB}\revabbr{BTB}	&	\multicolumn{7}{c}{No detectable MCE} \\
			\del{\BHB}\revabbr{BHB}	&  217.2		& 329.8		& 635.6     & 710.1  	  & — 	 & —	   & — \\
			\del{\BEB}\revabbr{BEB}	&  103.0		& 109.7		& 129.8     & 145.2  	  & 258.0 	 & 294.2	   & 2043.7 \\
			\del{\BDB}\revabbr{BDB}	&  73.0		& 79.9		& 97.4     & 87.8  	  & 118.4 	 & 164.3	   & 301.0 \\
			\del{\BYB}\revabbr{BYB}	&  25.6		& 42.4		& 82.6     & 81.3  	  & 116.8 	 & 153.5	   & 387.8 \\
        \bottomrule
		\end{tabular}
	\end{table}

	\begin{figure}
		\centering
		\includegraphics[width=\textwidth]{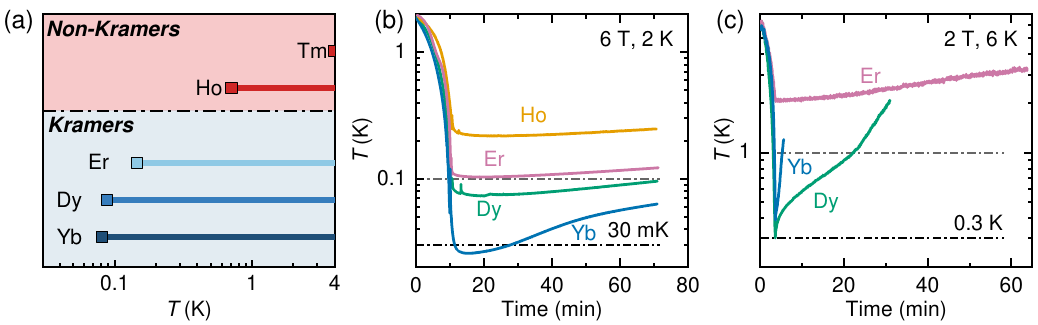}
		\caption{\label{fig:REComparision}  
		(a) Comparison of $T\rm_{min}$ across the \BRB series achieved under an initial condition of 4~T and 4~K. The horizontal dashed line separates the Kramers and non-Kramers compounds. (b,c) Temperature evolutions during demagnetization as a function of time for \BRB starting from 6~T and 2~K (b) and 2~T and 6~K (c), respectively.
		}
	\end{figure}

    \begin{figure}
		\centering
		\includegraphics[width=\textwidth]{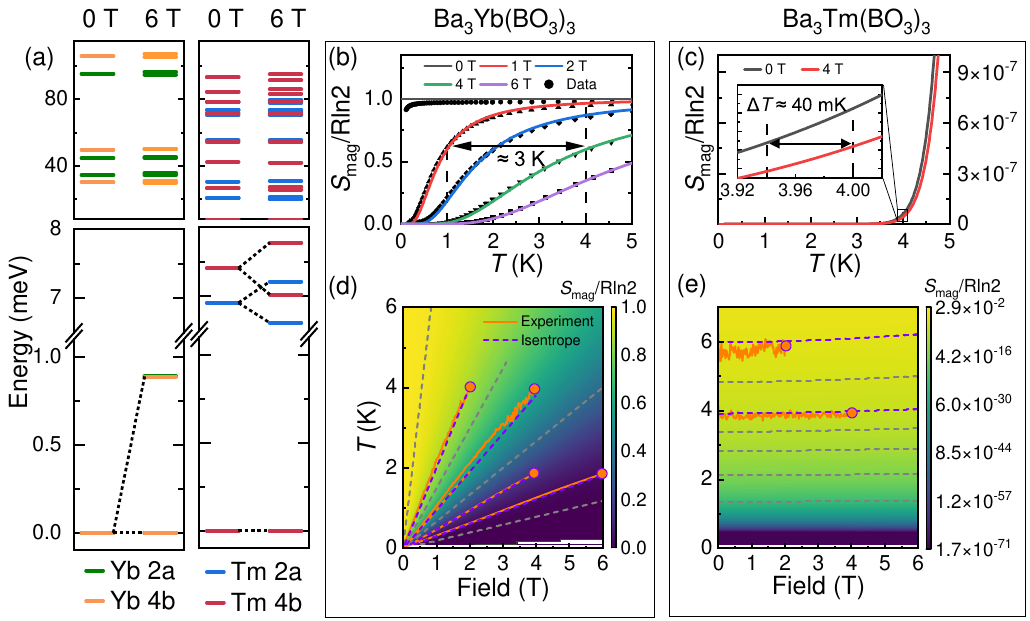}
		\caption{\label{fig:CEF}  
			(a) Calculated CEF energy levels of \del{\BYB}\revabbr{BYB} and \del{\BTB}\revabbr{BTB} from point-charge models, at zero field and under a $c$-axis magnetic field of 6 T.
            \rev{For each field, the ground state energy is set to zero.}
            (b,c) \rev{Calculated powder-averaged} magnetic entropy ($S\rm_{mag}$) as a function of temperature under different \del{$c$-axis} magnetic fields for \del{\BYB}\revabbr{BYB} (b) and \del{\BTB}\revabbr{BTB} (c). 
            \rev{The black dots in (b) represent $S\rm_{mag}$ derived from heat-capacity measurements under the corresponding magnetic fields.}
            The inset in (c) shows an enlarged view of the region around 4~K, highlighting the weak field dependence of $S\rm_{mag}$ in \del{\BTB}\revabbr{BTB}.
            (d,e) \rev{Comparison of calculated} powder-averaged \rev{magnetic} entropy landscapes \rev{and experimental quasi-ADR trajectories for} \del{\BYB}\revabbr{BYB} (d) and \del{\BTB}\revabbr{BTB} (e).
            \rev{Grey dashed lines represent calculated isentropes, while orange solid lines represent measured quasi-ADR temperature trajectories. 
            The circles indicate the starting conditions.}
            \del{as functions of temperature and magnetic field, with the isentropic lines shown in gray.}
		}
	\end{figure}
	
	\begin{table}
		\caption{ MCE parameters of selected magnetic refrigerants and \BRB compounds. $\rho\rm_{V}$ is volumetric density of magnetic ion and $S$ is the \del{full} entropy per mole of magnetic ions.
        $S\rm_{V}$ is the volumetric entropy density. CMN stands for Ce$_2$Mg$_3$(NO$_3$)$_{12}$· 24H$_2$O.
        \rev{For BYB, BEB, and BDB, $S=R\ln2$ represents the entropy of the ground-state Kramers doublet per mole of rare-earth ions.}%\SCw{or 2Rln2 for Er?}
		}
		\label{Table:MCEPara}
		\centering
		\begin{tabular}{
        l
        c
        S[table-format=2.2]
        c
        S[table-format=3.1]
        c}
        \toprule
			Compound & Magnetic Ion & {$\rho\rm_{V}$ (nm$^{-3}$)} & $S$ & {$S\rm_{V}$ (mJ K$^{-1}$ cm$^{-3}$)} & {Melting Point ($^\circ \rm{C}$)}\\
			\midrule
			FAA	& Fe$^{3+}$ &2.14	& $R$ln6		& 53 & 40\cite{Hagmann1994}\\
			CPA	& Cr$^{3+}$	&2.21   & $R$ln4		& 42 & 89\cite{Hagmann1994}\\
			CMN	& Ce$^{3+}$	&1.65   & $R$ln2		& 16 & {—} \\
			\midrule
			%KBaYb(BO$_3$)$_2$ & \Ybion	 & 6.71 & $R$ln2	& 64 & {—} \\
			\del{\BYB}\revabbr{BYB} & \Ybion	& 4.48   & $R$ln2	& 42.8 & {> 900}\\
			\del{\BEB}\revabbr{BEB} & \Erion	& 4.45   & $R$ln2	& 42.6 & {> 900}\\
			\del{\BDB}\revabbr{BDB} & \Dyion	& 4.41   & $R$ln2 	& 42.2 & {> 900}\\
            \bottomrule
		\end{tabular}   
	\end{table}

	The lowest attainable temperature ($T\rm_{min}$) under adiabatic demagnetization is a key metric for evaluating the magnetocaloric performance, and the values across the \BRB series are summarized in Table~\ref{Table:LowestT}.
	A clear trend emerges \rev{within this series}: non-Kramers compounds systematically exhibit \del{worse}\rev{weaker cooling} performance compared to the Kramers counterparts under representative conditions, as illustrated in Fig.~\ref{fig:REComparision}.
	While \del{\BHB}\revabbr{BHB} shows only limited cooling and reaches relatively high base temperatures, \del{\BTB}\revabbr{BTB} exhibits no detectable temperature change during demagnetization.
	In contrast, Kramers-ion compounds display pronounced magnetocaloric responses. 
    For instance, under identical conditions of 4~K and 4~T (\rev{Fig.~\ref{fig:YbDyEr} and} Fig.~\ref{fig:REComparision}(a)), even the least effective member \del{\BEB}\revabbr{BEB} reaches $\sim$145~mK, while others achieve substantially lower temperatures. Similar trends are observed for other initial conditions (Fig.~\ref{fig:REComparision}(b,c)).
    
	This systematic difference highlights the central role of the CEF scheme in determining low-temperature magnetocaloric behavior. 
    To understand the microscopic origin of this effect, CEF calculations \del{using a point-charge model}were performed \rev{to calculate the isothermal magnetic entropy changes ($-\Delta S\rm_{mag}$) of the three Kramers members and the ADR responses} for representative Kramers and non-Kramers systems, \del{\BYB}\revabbr{BYB} and \del{\BTB}\revabbr{BTB}, respectively \cite{PyCrystalField}.
    \rev{The point-charge parameters for BYB, BTB, and BDB are provided in the SI \cite{SI}, while the CEF model for BEB was adopted from Ref.~\citenum{Ennis2024}.}\del{(see Table S3 in the Supporting Information)}
    \rev{Although the point-charge model ignores effects such as covalency, local structural distortions, and phonon couplings and has its limitations in accurately predicting the CEF scheme, it has still been a good approximation to understand the CEF levels and is sufficient for our purpose of illustrating the relation between CEF scheme and corresponding MCEs.
    In fact, these models qualitatively reproduce the entropy change of Kramers members, as shown in Fig.~\ref{fig:DRHC}(b).}

    As shown in Fig.~\ref{fig:CEF}(a), the calculated CEF levels of the two nonequivalent rare-earth sites (Wyckoff 2a and 4b) exhibit distinct field-dependent splitting behaviors under a $c$-axis magnetic field.
    In \del{\BYB}\revabbr{BYB}, \del{the ground state and low-lying excited states are symmetry-protected doublets that are easily split by an external magnetic field, enabling  significant entropy modulation}\rev{the well-isolated Kramers ground-state doublet is split by the magnetic field, enabling substantial modulation of the low-temperature magnetic entropy}.
    In contrast, \del{\BTB}\revabbr{BTB} possesses a singlet ground state with the first excited doublet separated by a \del{large}\revNotShow{sizable} energy gap, making these excited states thermally inaccessible at low temperatures.
    Consequently, field-induced splitting of these high-energy doublets in \del{\BTB}\revabbr{BTB} has little impact on its available magnetic entropy.
    
    This contrast is directly reflected in the entropy evolution $S\rm_{mag}(T)$ (Fig.~\ref{fig:CEF}(b,c)), where the entropy of \del{\BYB}\revabbr{BYB} is strongly field-dependent, while that of \del{\BTB}\revabbr{BTB} remains nearly unchanged.
    For \del{\BYB}\revabbr{BYB}, the zero-field entropy maintains a finite value of $R$ln2 at low temperatures, due to the two-fold degeneracy of the ground-state doublet.
    The application of a magnetic field breaks this degeneracy and significantly modulates the entropy, leading to a large temperature drop during adiabatic demagnetization.
    For example, during an adiabatic process from 4~T to \del{0.5}\rev{1}~T, \del{\BYB}\revabbr{BYB} is expected to exhibit a significant cooling effect from 4~K to \del{0.5~K}\rev{1~K (Fig.~\ref{fig:CEF}(b))}.
    In contrast, \del{\BTB}\revabbr{BTB} exhibits a \revNotShow{very} weak\del{inverse} MCE, showing only a minimal entropy change and a tiny temperature drop ($\Delta T \approx \del{34} \rev{40}$~mK) upon \del{increasing the magnetic field} \rev{demagnetization} from \del{0~T}\rev{4~T} to \del{4~T}\rev{0~T} (Fig.~\ref{fig:CEF}(c)).
    \rev{These contrasting CEF-dominated MCEs are further illustrated in the calculated powder-averaged entropy landscapes  (Fig.~\ref{fig:CEF}(d,e)), which connect the calculated entropy distributions with the measured quasi-ADR responses.
    For \del{\BYB}\revabbr{BYB}, the experimental trajectory closely follows the isentropic lines, showing a pronounced temperature decrease upon demagnetization.
    In contrast, the quasi-ADR response of \del{\BTB}\revabbr{BTB} remains nearly constant, consistent with the negligible field dependence of magnetic entropy.}
    \rev{Notably, despite its approximations, the point-charge model shows excellent agreement with the experimental $S\rm_{mag}(T)$ in Fig.~\ref{fig:CEF}(b) and reproduces the measured quasi-ADR trajectories in Fig.~\ref{fig:CEF}(d,e), supporting its validity in describing the CEF-driven magnetocaloric behavior of these compounds.}
    \del{The powder-averaged entropy landscapes  (Fig.~\ref{fig:CEF}(d,e)) further support this scenario, with representative isentropic lines in good agreement with the measured $T(H)$ curves.}

	Such a comparison \del{establishes a clear design principle for sub-Kelvin ADR refrigerants: efficient magnetocaloric performance requires low-energy}\rev{highlights the importance of low-temperature-active} CEF states that can be effectively tuned by magnetic fields to modulate the magnetic entropy, as exemplified by Kramers doublets.
    Consistent with this \del{principle}\revNotShow{picture}, all three Kramers-ion compounds exhibit pronounced MCEs and achieve base temperatures well below or comparable to 100 mK, demonstrating their effectiveness as sub-Kelvin ADR refrigerants.
    \del{This principle is further illustrated within Kramers-ion systems by \BEB, where additional low-lying CEF levels lead to more complex temperature evolutions and higher final temperatures during ADR measurements.
    In comparison, systems lacking these additional low-energy levels, such as \BYB and \BDB, exhibit more pronounced MCEs with distinct cooling functionalities.}
    Among them, \del{\BYB}\revabbr{BYB} stands out for its exceptional performance, reaching an ultra-low temperature of 25.6~mK from an initial state of 2~K and 6~T (Fig.~\ref{fig:REComparision}(b)), which compares favorably with other state-of-the-art sub-Kelvin refrigerants \cite{Xiang2024,ZhangCD2024,Xiang2023KBGB,ZhangXC2024,WangBJ2024,WangYP2024}. 
    \del{This outstanding performance originates from extremely weak magnetic interactions and strong geometric frustration, which suppress magnetic ordering and preserve magnetic entropy down to very low temperatures, making}\rev{The weak magnetic interactions in BYB favor the retention of magnetic entropy down to low temperatures, potentially assisted by geometric frustration. 
    Here, magnetic dipolar interactions between \Ybion may contribute to low-temperature correlations beyond the single-ion CEF description \cite{Bag2021}.
    The ultra-low temperature achieved makes} \del{\BYB}\revabbr{BYB} particularly suitable as a lower-stage refrigerant in a cascade ADR system.
    Complementarily, \del{\BDB}\revabbr{BDB} exhibits superior performance under low-field conditions (Fig.~\ref{fig:REComparision}(c)), achieving a lower temperature and longer hold time than \del{\BYB}\revabbr{BYB} when demagnetized from 2~T at 6~K.
    This behavior is likely associated with the interplay between moderate interaction scales and field-induced spin fluctuations, highlighting \del{\BDB}\revabbr{BDB}'s potential for compact low-field ADR applications.
    \rev{In BEB, the low-lying excited Kramers doublet contributes to the enhanced isothermal magnetic entropy change at higher temperatures (Fig.~\ref{fig:DRHC}(b)).
    A four-level model further illustrates how the relative Zeeman splitting of the excited and ground-state doublets can either enhance or suppress adiabatic cooling [Sec.3 in the SI\cite{SI}].}

	In addition to the lowest attainable temperature $T\rm_{min}$, the volumetric magnetic entropy density $S\rm_V$ represents another important metric.
	As summarized in Table~\ref{Table:MCEPara}, \del{\BYB}\revabbr{BYB}, \del{\BEB}\revabbr{BEB} and \del{\BDB}\revabbr{BDB} exhibit entropy densities exceeding those of conventional refrigerants such as cerium magnesium nitrate (CMN) ($S$ = 1/2) and approaching those of CPA ($S$ = 3/2) and FAA ($S$ = 5/2), despite hosting only effective spin-1/2 moments.
    Notably, this relatively high entropy density originates from the compact arrangement of magnetic ions in the lattice, with a volumetric ionic density ($\rho\rm_V$) more than twice that of hydrated paramagnets, where large separations between the magnetic ions limit $\rho\rm_V$.
    Furthermore, the absence of water molecules in the \BRB borate family enhances the chemical and thermal stability, as reflected in their high melting points (Table~\ref{Table:MCEPara}), which enable operation under high vacuum and improved resistance to thermal cycling, both of which are advantageous for practical cryogenic applications \cite{Hagmann1994}.
    
	While large spin degeneracy can provide substantial magnetic entropy, our results \del{demonstrate that low-energy, field-tunable CEF states are essential for}\rev{highlight the importance of low-energy, field-tunable CEF states in} effectively utilizing this entropy in magnetocaloric cooling. 
    In Kramers-ion systems, the ground state \del{is reduced to effective spin-1/2 doublets}\rev{can form an effective spin-1/2 doublet}, concentrating the entropy at low energies where it remains accessible and can be efficiently tuned by external magnetic fields. 
    This combination of compact magnetic-ion arrangements, chemical stability, and tunable low-energy entropy, together with low attainable temperatures, underscores the advantage of \del{frustrated}\rev{triangular-lattice} rare-earth magnets as promising candidates for next-generation sub-Kelvin ADR.

    \section{4. Conclusions}
    
		In summary, we have synthesized and systematically investigated the structural, magnetic, and magnetocaloric properties of the triangular-lattice borate family \BRB (RE = Dy, Ho, Er, Tm, Yb).
		Pronounced MCEs are observed in all Kramers-ion compounds, with \BYB reaching an ultra-low temperature of 25.6~mK, \BDB exhibiting efficient cooling under low magnetic fields, and \BEB reaching \del{the lowest}\rev{a minimum} temperature of 103~mK, while \BTB shows essentially non-magnetic behavior in the Kelvin regime.
        These results reveal a clear correlation between CEF ground states and magnetocaloric performance.
        In particular, low-energy CEF states, especially Kramers doublets, can be efficiently tuned by magnetic fields to modulate magnetic entropy, thereby enabling strong MCEs at low temperatures.
        \del{This establishes a general chemical design principle for high-performance ADR materials.}More broadly, our work demonstrates that \del{frustrated}\rev{triangular-lattice} rare-earth magnets provide a versatile platform for sub-Kelvin refrigeration, where distinct cooling functionalities can be realized within a single material family.
        The combination of tunable CEF states\del{, magnetic frustration,} and diverse interaction scales\rev{, potentially assisted by geometric frustration,} \del{offers a promising route toward the design} \rev{provides useful insights into the evaluation and development} of next-generation \rev{rare-earth-based} solid-state refrigerants.
        \del{The engineering of materials based on the CEF effects represents a promising pathway toward efficient and versatile cooling solutions for a variety of applications, from quantum technologies to fundamental physics.}

\section*{Acknowledgements}

%Please use ``The authors thank \ldots'' rather than ``The authors would like to thank \ldots''.
We acknowledge the financial support from 
the National Key Projects for Research and Development of China (Grant No. 2023YFA1406003), 
the National Natural Science Foundation of China (Grants No. 12574154, 12074024, and 12404180), 
the Fundamental Research Funds for the Central Universities in China, 
the Chinese Academy of Sciences under contract numbers XDB1270000, and 
the Large Scientific Facility Open Subject of Songshan Lake (Dongguan, Guangdong, No. KFKT2022B05). 
This work is also supported by the Synergetic Extreme Condition User Facility (SECUF, https://cstr.cn/31123.02.SECUF). 
We thank the staff members of the Multi-Physics Instrument (https://cstr.cn/31113.02.CSNS.MPI) at the China Spallation Neutron Source (CSNS) (https://cstr.cn/31113.02.CSNS ), for providing technical support and assistance in data collection and analysis.
\rev{Inelastic neutron scattering experiments at ISIS Neutron and Muon Source were supported by beamtime allocation RB2490009 (https://doi.org/10.5286/ISIS.E.RB2490009).
Parts of the inelastic neutron scattering experiments were performed on the High Energy Direct Geometry Time-of-flight Spectrometer, China Spallation Neutron Source (Instrument ID:Sun Yat-sen University-2025576526,CAS-31113.02.CSNS.HD).}

\section*{Supporting information}

%A listing of the contents of each file supplied as Supporting Information should be included. For instructions on what should be included in the Supporting Information as well as how to prepare this material for publications, refer to the journal's Instructions for Authors.

The following files are available free of charge.

 \begin{itemize}
%   \item Filename-1: brief description
%   \item Filename-2: brief description
    \item[] Figures of XRD Rietveld refinements for \BRB (RE = Dy, Ho, Tm) and combined XRD and NPD Rietveld refinements for \BYB and \BEB; tables of lattice constants for \BRB and atomic parameters for \BYB and \BEB; CEF Hamiltonians used in the main text\rev{; inelastic neutron scattering results for \BYB and \BTB; details of heat capacity measurements and magnetic entropy calculations; analysis of the effects of additional low-lying CEF doublets using a four-level model; thermometer calibration and temperature measurements.}
 \end{itemize}

%%%%%%%%%%%%%%%%%%%%%%%%%%%%%%%%%%%%%%%%%%%%%%%%%%%%%%%%%%%%%%%%%%%%%
%% If you are using classical BibTeX rather than biblatex,
%% remove the \printbibliography and uncomment the \bibliograpy one
%%%%%%%%%%%%%%%%%%%%%%%%%%%%%%%%%%%%%%%%%%%%%%%%%%%%%%%%%%%%%%%%%%%%%
%\printbibliography
\bibliography{AbbreviatedRef.bib}

\end{document}